\pdfoutput=1
\documentclass[journal]{IEEEtran}
\usepackage{amsmath,amsfonts,amssymb,mathtools}
\usepackage{cite}
\usepackage{graphicx}
\usepackage{array}
\usepackage{stfloats}
\usepackage{url}

\newcommand{\E}{\mathbb{E}}
\newcommand{\Ne}{N_{\mathrm{e}}}   
\newcommand{\De}{D_{\mathrm{e}}}   
\newcommand{\Fex}{F_{\mathrm{ex}}}
\newtheorem{proposition}{Proposition}
\newtheorem{corollary}{Corollary}

\newif\ifarxiv
\arxivtrue

\begin{document}

\title{DELTA: Dual-Delay Early-and-Late Tap \\Allocation for Pipelined LMS Adaptive Filters}

\author{Mohd~Tasleem~Khan,~\IEEEmembership{Senior~Member,~IEEE}%
\ifarxiv
\thanks{This work has been submitted to the IEEE for possible publication.
Copyright may be transferred without notice, after which this version may no
longer be accessible.}%
\fi}

\maketitle

\begin{abstract}
Pipelining the least-mean-square (LMS) algorithm for high-throughput hardware
delays every coefficient update, which narrows the stable step-size range and
raises the misadjustment. This letter proposes DELTA, a dual-delay LMS
algorithm in which only the newest taps close a short adaptation loop,
while the output of the remaining taps is formed outside it and these taps
keep the full pipeline delay. For white Gaussian input and any tap-dependent
delay profile, an exact mean-square analysis under the independence
assumption is derived as a lag-moment recursion whose order does not depend
on the filter length, with the misadjustment in closed form and the
step-size bound from one scalar equation. A first-order reduction yields an explicit bound and shows that
the delay profile enters the misadjustment through its sum. With 24 of 32
taps in the short loop and one extra multiplication per sample, DELTA raises
the step-size bound of delayed LMS by 32\% in theory and by at least 19\% in
simulation, and converges 1.35 times faster at a misadjustment of one.
\end{abstract}


\section{Introduction}\label{sec:intro}
\IEEEPARstart{S}{ixth-generation} (6G) systems target terabit-per-second
data rates using bandwidths above 100~GHz~\cite{rappaport2019wireless}. At
clock rates of a few gigahertz, the baseband must process many samples per
clock cycle, so every block must be parallelized and
pipelined~\cite{sarieddeen2024bridging}, including the adaptive filters used
for equalization, interference cancellation and
predistortion~\cite{khan2021pipelined}. In least-mean-square (LMS)
adaptation~\cite{haykin2014adaptive,sayed2003fundamentals}, the error at time
$n$ depends on the coefficients updated at $n-1$, so filtering, subtraction
and update must close within one sample period.

The delayed LMS (DLMS) algorithm~\cite{long1989lms} updates the coefficients
with an error and input that are $D$ samples old and thereby admits $D$
pipeline stages in the loop. It underlies high-speed FPGA and ASIC adaptive
filters~\cite{yi2005high,ting2005virtex,meher2011high,meher2014area,meher2014critical,khan2022high,khan2024application},
whereas pipelining without adaptation delay costs additional
arithmetic~\cite{douglas1998pipelined}. In these designs, $D$ follows from the
throughput target, and every coefficient follows a stale gradient, which
narrows the stable step-size range, slows convergence and raises the
misadjustment. This penalty has been analyzed through mean-based
bounds~\cite{kabal1983stability,long1989lms,long1992corrections}, eigenvalue
and root conditions~\cite{rupp1994analysis,ernst1995analysis},
leakage~\cite{tobias2004leaky} and first-order closed
forms~\cite{khan2023stochastic}, always with the same delay for every tap.

The delay need not be uniform. In the transpose-form LMS filter, the delay
varies across taps~\cite{meher2014critical}, but its analysis covers only the
mean coefficients~\cite{jones1992learning}. A non-uniform delay can also be
allocated by design: the output contribution of older input samples can be
formed ahead of time, so only the newest taps must close a short loop.
Besides the pipeline depth $D$, which fixes the throughput, the designer then
chooses how many taps share this loop. Exploiting this second design axis
requires a mean-square analysis with a tap-dependent delay, which, to the
author's knowledge, has not been reported.

This letter proposes DELTA (dual-delay early-and-late tap allocation), in
which the $\Ne$ newest taps use a short delay $\De$ and the others the full
delay $D$, with DLMS and LMS as special cases; implementation results are
outside its scope. The contributions are as follows.
\begin{enumerate}
\item DELTA, whose late-tap output is formed outside the adaptation loop,
so that only the $\Ne$ early taps close a short loop, at one extra
multiplication per sample and no extra storage.
\item An exact mean-square analysis, under the independence assumption,
for any tap-dependent delay profile, of order independent of the filter
length, with a closed-form steady state that gives the misadjustment and the
step-size bound, and a first-order reduction that gives an explicit bound and
shows that the delay profile enters the misadjustment through its sum.
\item The stability and convergence trade-offs of DELTA in $\Ne$ and
$\De$, confirmed by simulation for white and correlated input.
\end{enumerate}
The remainder of this letter is organized as follows:
Section~\ref{sec:alg} presents the DELTA algorithm, Section~\ref{sec:analysis}
derives its mean-square behavior, Section~\ref{sec:res} discusses the results,
and Section~\ref{sec:conc} concludes.

\section{DELTA Algorithm}\label{sec:alg}
\subsection{Update}
Let $\mathbf x_n=[x(n),\ldots,x(n-N+1)]^T$ be the input vector of an $N$-tap
filter with coefficients $\mathbf w_n$, and let the error be
\begin{equation}
e(n)=d(n)+z(n)-\mathbf w_n^T\mathbf x_n,
\label{eq:error}
\end{equation}
where $d(n)$ is the plant output and $z(n)$ is additive noise. DLMS updates
all taps with the error and input from $D$ samples earlier,
$\mathbf w_{n+1}=\mathbf w_n+\mu\,e(n-D)\,\mathbf x_{n-D}$~\cite{long1989lms}.
DELTA partitions the taps into an early set $\mathcal E=\{1,\ldots,\Ne\}$,
holding the $\Ne$ newest samples, and a late set
$\mathcal L=\{\Ne+1,\ldots,N\}$, and gives tap $i$ the delay
\begin{equation}
\delta_i=\begin{cases} \De, & i\in\mathcal E,\\ D, & i\in\mathcal L,\end{cases}
\qquad 0\le \De\le D .
\end{equation}
Each tap is updated with the error and input sample of its own delay,
\begin{equation}
w_i(n+1)=w_i(n)+\mu\,e(n-\delta_i)\,x(n-\delta_i-i+1).
\label{eq:delta}
\end{equation}
DELTA reduces to DLMS for $\Ne=0$ or $\De=D$, and to LMS for $\De=D=0$.
With $y_{\mathcal E}(n)=\sum_{i\in\mathcal E}w_i(n)x(n-i+1)$ and
$y_{\mathcal L}(n)=\sum_{i\in\mathcal L}w_i(n)x(n-i+1)$, the error in
\eqref{eq:error} is $e(n)=d(n)+z(n)-y_{\mathcal E}(n)-y_{\mathcal L}(n)$.
The analysis in Section~\ref{sec:analysis} holds for any profile
$\delta_i$.

\subsection{Mechanism of the Short Loop}\label{sec:mech}
The adaptation delay of a pipelined LMS filter is the number of registers
in its feedback loop, which comprises the filtering products, their
summation, the error subtraction and scaling, the distribution of the error to
the taps and the update. In DLMS, all $N$ taps lie in this loop. DELTA removes
the late taps from it. The coefficients that form $y_{\mathcal L}(n)$ were
last updated with $e(n-1-D)$, and the inputs they multiply are at least $\Ne$
samples old, so the late products and their sum can be computed in a pipeline
of up to $D-\De$ stages and enter the error node as one precomputed term. The
loop that must close within $\De$ samples thus contains only the $\Ne$ early
taps next to the error node, with an $\Ne$-input summation and the error
distributed to $\Ne$ taps instead of $N$.

With a balanced adder tree and a single broadcast of the error, the two
loops differ by only $\lceil\log_2(N/\Ne)\rceil$ adder stages. In array
realizations, where partial sums and the error pass from cell to cell through
registers, both paths grow linearly with the number of taps, so $\De$ is set
by $\Ne$ cells and $D$ by $N$ cells. DELTA targets this second case.

\subsection{Computational Complexity}
DELTA needs $2N+2$ multiplications and
$2N$ additions per sample, one multiplication more than LMS and DLMS, for the
second scaled error $\mu e(n-\De)$. Both tap sets share the input delay line
of $N+D$ samples and the error delay line of $D$ samples, so the storage
equals that of DLMS; DELTA differs from DLMS only in which taps share the
short loop.

\section{Mean-Square Analysis}\label{sec:analysis}
\subsection{Assumptions and Mean Behavior}
The analysis adopts the independence assumptions
of~\cite{feuer1985convergence,khan2023stochastic}: $x(n)$ is zero-mean white
Gaussian with power $\sigma^2$; $z(n)$ is zero-mean white noise of variance
$\xi_{\min}$, independent of the input; and the coefficients are independent
of the regressor they multiply. With plant $\mathbf w^o$,
$\mathbf v_n=\mathbf w_n-\mathbf w^o$ and the normalized step size
$u=\mu\sigma^2$, (\ref{eq:delta}) becomes
\begin{equation}
v_i(n+1)=v_i(n)-\mu\,x(m_i-i+1)\big[\mathbf x_{m_i}^T\mathbf v_{m_i}-z(m_i)\big],
\label{eq:vrec}
\end{equation}
with $m_i=n-\delta_i$. The mean of each tap converges if and only if
$0<u<2\sin\!\big(\pi/(2(2\delta_i+1))\big)$~\cite{long1989lms}, a condition set
by $D$ and, for moderate and long filters, looser than the mean-square one
below.

\subsection{Exact Lag-Moment Recursion}
Let $\kappa_i(n)=\E[v_i^2(n)]$ and define the lag moment
$P_i(n,s)=\E[v_i(n)v_i(n-s)]$, with $P_i(n,0)=\kappa_i(n)$, as
in~\cite{khan2023stochastic}, where their recursion is combined with
first-order approximations; here it is used without approximation.

\begin{proposition}\label{prop:rec}
Under the assumptions of Section~\ref{sec:analysis}-A and for any delay
profile $\delta_i$, the moments of DELTA obey
\begin{multline}
\kappa_i(n+1)=\kappa_i(n)-2u\,P_i(n,\delta_i)\\
+u^2\Big[\kappa_{\mathrm{tot}}(n-\delta_i)+2\kappa_i(n-\delta_i)+\xi_{\min}/\sigma^2\Big],
\label{eq:krec}
\end{multline}
where $\kappa_{\mathrm{tot}}(n)=\sum_{p=1}^{N}\kappa_p(n)$, and, for
$1\le s\le\delta_i$,
\begin{equation}
P_i(n,s)=P_i(n-1,s-1)-u\,P_i\big(n-s,\;\delta_i+1-s\big).
\label{eq:Prec}
\end{equation}
For $\mathbf w_0=\mathbf 0$, $\kappa_i(0)=(w^o_i)^2$, and the
mean-square error (MSE) is
\begin{equation}
\xi(n)=\xi_{\min}+\sigma^2 \kappa_{\mathrm{tot}}(n).
\label{eq:mse}
\end{equation}
\end{proposition}

\begin{IEEEproof}
Coefficient $v_i(n)$ contains only updates that
use data up to time $m_i-1$, so $v_i(n)$ and $\mathbf v_{m_i}$ are independent
of $\mathbf x_{m_i}$. Squaring (\ref{eq:vrec}) and using
$\E[x_i^2(\mathbf x^T\mathbf v)^2]=\sigma^4(\sum_p v_p^2+2v_i^2)$ for
zero-mean white Gaussian $\mathbf x$ gives (\ref{eq:krec}); off-diagonal
moments of $\mathbf v$ do not enter, because the input is white. For
$1\le s\le\delta_i$, (\ref{eq:Prec}) follows from (\ref{eq:vrec}) at time
$n-1$, since $v_i(n-s)$ uses data only up to $n-s-1-\delta_i<n-1-\delta_i$.
For $\mathbf w_0=\mathbf 0$, $v_i(t)=-w^o_i$ for $t\le\delta_i$, which fixes
the initial lag moments.
\end{IEEEproof}

Taps with the same delay share one recursion and are coupled to the
others only through $\kappa_{\mathrm{tot}}$, so summing (\ref{eq:krec}) and
(\ref{eq:Prec}) over each group $\mathcal G\in\{\mathcal E,\mathcal L\}$ gives
a recursion of the same form for $\sum_{i\in\mathcal G}\kappa_i$ and
$\sum_{i\in\mathcal G}P_i$, with the term $\kappa_{\mathrm{tot}}+\xi_{\min}/\sigma^2$
multiplied by $|\mathcal G|$.

\subsection{Exact Steady State and Step-Size Bound}
In steady state, $\kappa_i(n)\to\kappa_i$ and $P_i(n,s)\to r_s\kappa_i$, where
the lag ratios $r_s$ depend only on the delay $\delta=\delta_i$ and on $u$.
Substituting into (\ref{eq:Prec}) gives the $\delta\times\delta$ linear system
\begin{equation}
r_0=1,\qquad r_s=r_{s-1}-u\,r_{\delta+1-s},\quad s=1,\ldots,\delta.
\label{eq:rss}
\end{equation}

\begin{proposition}\label{prop:ss}
With $\theta=2\arcsin(u/2)$, the solution of \eqref{eq:rss} gives
\begin{equation}
r_\delta(u)=\frac{\cos\big((\pi+(2\delta-1)\theta)/4\big)}
{\cos\big((\pi-(2\delta+1)\theta)/4\big)},
\label{eq:rclosed}
\end{equation}
the steady-state excess MSE of DELTA is
\begin{equation}
\xi_{\mathrm{ex}}=\xi_{\min}\frac{\Fex}{1-\Fex},\qquad
\Fex(u)=\sum_{i=1}^{N}\frac{u}{2\big(r_{\delta_i}-u\big)},
\label{eq:Fex}
\end{equation}
and its step-size bound $u_{\mathrm{crit}}$ is the smallest root of
\begin{equation}
\frac{\Ne\,u}{2\big(r_{\De}(u)-u\big)}+\frac{(N-\Ne)\,u}{2\big(r_{D}(u)-u\big)}=1.
\label{eq:uex}
\end{equation}
\end{proposition}

\begin{IEEEproof}
With $u=2\sin(\theta/2)$ and $c=(\delta+1)/2$, the trial solution
$r_s=A\cos(\theta(s-c)+\beta)$ satisfies (\ref{eq:rss}) for every $s$ if
$\beta=\pi/4+\theta/4$, and $r_0=1$ fixes $A$, giving (\ref{eq:rclosed}). In steady state, (\ref{eq:krec}) gives
$\kappa_i=u(\kappa_{\mathrm{tot}}+\xi_{\min}/\sigma^2)/[2(r_{\delta_i}-u)]$,
and summing over the taps gives (\ref{eq:Fex}). The steady state is positive
and finite only while $\Fex(u)<1$, which gives (\ref{eq:uex}).
\end{IEEEproof}

The lag ratios satisfy $r_0=1$, $r_1=1/(1+u)$ and $r_\delta=1-u\delta+O(u^2)$,
and the misadjustment is $\mathcal M=\xi_{\mathrm{ex}}/\xi_{\min}=\Fex/(1-\Fex)$.
For $\delta_i=0$, (\ref{eq:Fex}) reduces to the LMS result for Gaussian
input~\cite{feuer1985convergence}, $F_{\mathrm{LMS}}(u)=Nu/(2-2u)$, and for
DLMS, (\ref{eq:uex}) reduces to $r_D(u)=(N+2)u/2$. The bound is found by a
scalar root search.

\begin{figure}[!t]
\centering
\includegraphics[width=0.73\linewidth]{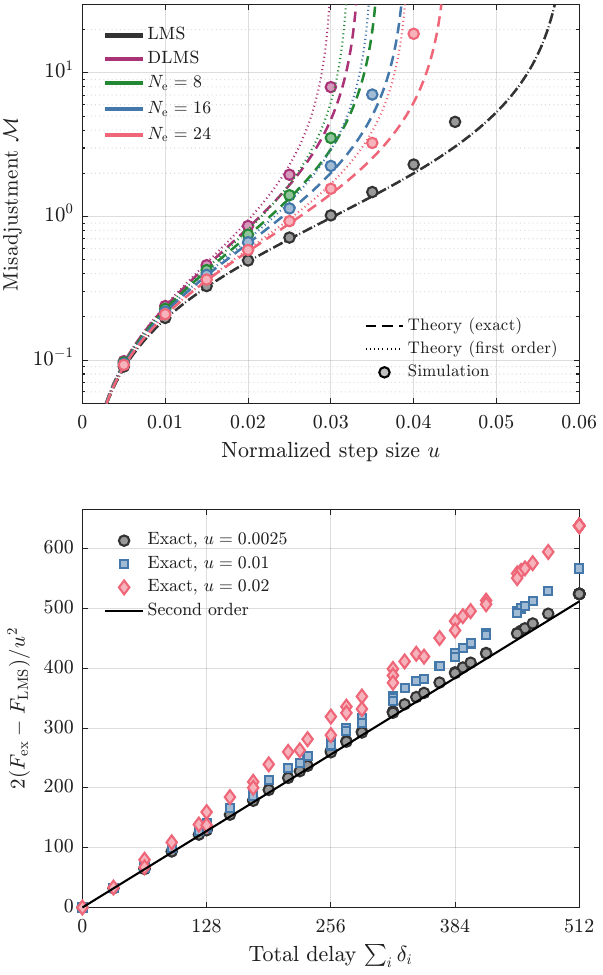}
\caption{Top: misadjustment against $u$ for $\xi_{\min}=0.01$ and $\De=1$.
Bottom: delay-induced part of $\Fex$ against the total delay for
$\Ne\in\{0,4,\ldots,32\}$ and $\De\in\{0,1,2,4,8,16\}$, with the second-order
prediction (\ref{eq:Fmom}).}
\label{fig:misadj}
\end{figure}

\subsection{First-Order Bound and Delay Moments}
Setting all lag moments on the right of (\ref{eq:Prec}) equal to $\kappa_i$,
as in~\cite{khan2023stochastic}, gives $r_{\delta}\approx 1-u\delta$, and
(\ref{eq:Fex}) becomes
\begin{equation}
F(u)=\frac{\Ne\,u}{2-2u(1+\De)}+\frac{(N-\Ne)\,u}{2-2u(1+D)}.
\label{eq:F}
\end{equation}

\begin{corollary}\label{cor:fo}
With $a=1+\De$, $b=1+D$, $\gamma_1=N+2(a+b)$ and
$\gamma_2=2ab+\Ne b+(N-\Ne)a$, the first-order bound of DELTA, the unique
root of $F(u)=1$ in $(0,1/b)$, is
\begin{equation}
u_{\mathrm{fo}}=\frac{\gamma_1-\sqrt{\gamma_1^2-8\gamma_2}}{2\gamma_2}
=\frac{4}{\gamma_1+\sqrt{\gamma_1^2-8\gamma_2}},
\label{eq:fo}
\end{equation}
and, with the mean delay $\bar\delta=[\Ne\De+(N-\Ne)D]/N$, it satisfies
\begin{equation}
\frac{2}{N+2+2D}\le u_{\mathrm{fo}}\le\frac{2}{N+2+2\bar\delta}.
\label{eq:bracket}
\end{equation}
\end{corollary}

\begin{IEEEproof}
$F$ increases from $F(0)=0$ to infinity as $u\to1/b$, so $F(u)=1$ has a
unique root in $(0,1/b)$. Multiplying $F(u)=1$ by $2(1-ua)(1-ub)$ gives
$2-\gamma_1u+\gamma_2u^2=0$, whose smaller root is (\ref{eq:fo}). Each term
of $F$ is increasing and convex in $1+\delta_i$, so replacing every delay by
$D$, or by $\bar\delta$ (Jensen's inequality), gives (\ref{eq:bracket}).
\end{IEEEproof}

The left side of (\ref{eq:bracket}) is the DLMS
bound~\cite{khan2023stochastic}, attained for $\Ne=0$, and for $N=32$,
$D=16$, $\De=1$ and $\Ne=16$, (\ref{eq:bracket}) gives
$0.0303\le0.0351\le0.0392$.

Expanding each term of $F$ as a geometric series shows how the delay profile
acts. For any profile $\delta_i$,
\begin{align}
\hspace{-0.2cm}F(u)&=\frac{u}{2}\sum_{k\ge0}u^k\sum_{i=1}^N(1+\delta_i)^k\nonumber\\
&=\frac{uN}{2}+\frac{u^2}{2}\Big[N+\sum_i\delta_i\Big]+\frac{u^3}{2}\sum_i(1+\delta_i)^2+\cdots
\label{eq:Fmom}
\end{align}
The first-order term equals that of LMS; the delays enter at second order
only through their sum, $\Ne\De+(N-\Ne)D$, and at third order through
$\sum_i(1+\delta_i)^2$, which for a fixed sum is smallest when the delays are
equal. Moving $\Ne$ taps from delay $D$ to $\De$ lowers every moment in
(\ref{eq:Fmom}), so DELTA lowers $F$, and hence the misadjustment
$\mathcal M=F+F^2+\cdots$, at every step size and raises the first-order
bound, as Fig.~\ref{fig:misadj} confirms for the exact $\Fex$. Under white
input, only the number of taps with each delay matters, not their positions;
the newest taps are moved because only they allow the short loop described in
Section~\ref{sec:mech}.

\begin{figure}[!t]
\centering
\includegraphics[width=0.73\linewidth]{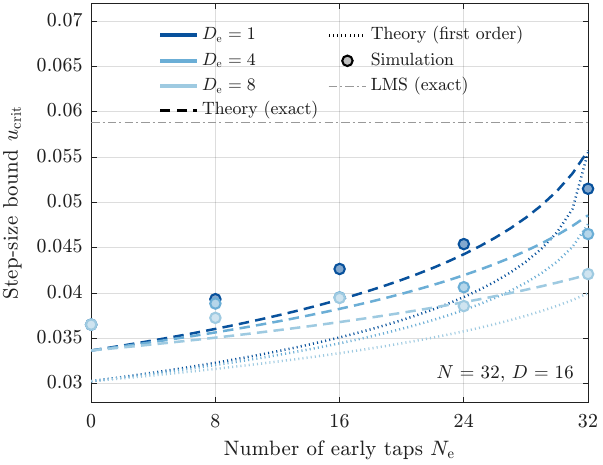}
\caption{Step-size bound against $\Ne$ for $N=32$, $D=16$ and
$\De\in\{1,4,8\}$; $\Ne=0$ is DLMS. Dashed: exact (\ref{eq:uex}); dotted:
first order (\ref{eq:fo}); markers: simulation.}
\label{fig:bound}
\end{figure}

\begin{figure*}[!t]
\centering
\includegraphics[width=1\linewidth]{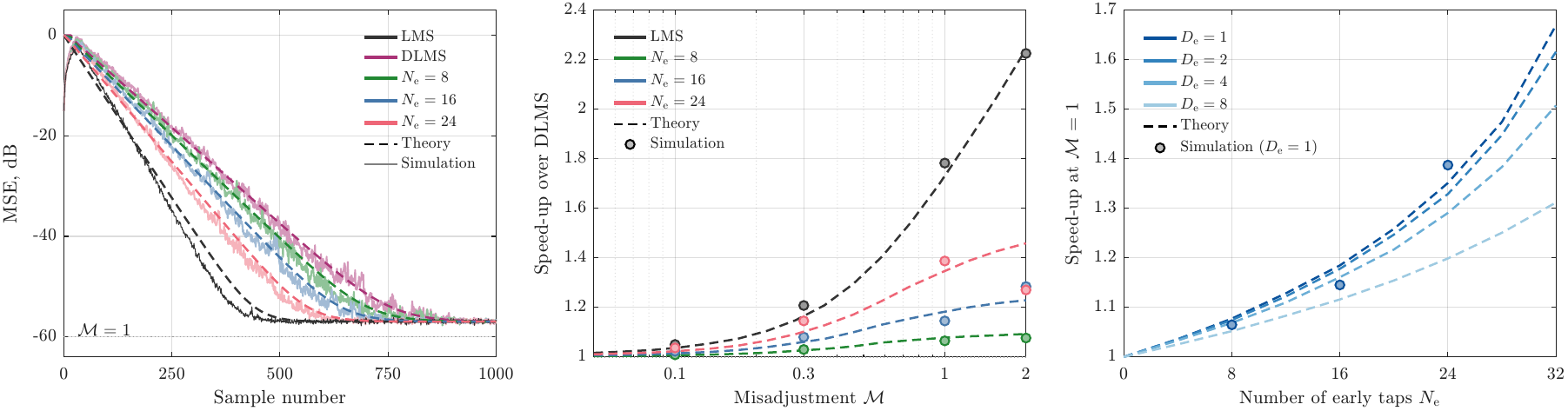}
\caption{Convergence at equal misadjustment, $u$ from
$\Fex(u)=\mathcal M/(1+\mathcal M)$, $\xi_{\min}=-60$~dB and $\De=1$ unless
stated. (a)~Learning curves for $\mathcal M=1$. (b)~Speed-up over DLMS in
samples to reach $-30$~dB. (c)~Speed-up at $\mathcal M=1$ against $\Ne$.}
\label{fig:conv}
\end{figure*}

\begin{figure}[!t]
\centering
\includegraphics[width=0.68\linewidth]{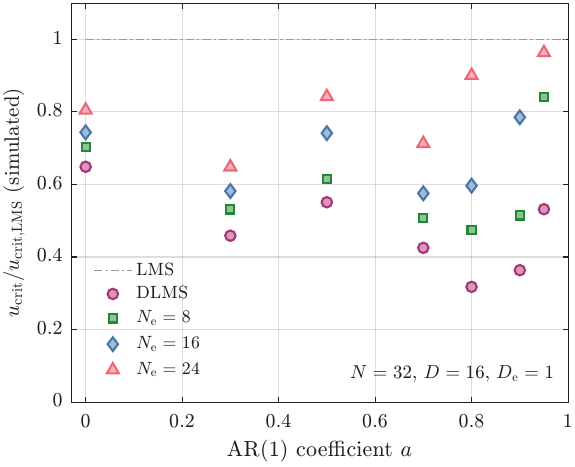}
\caption{Simulated step-size bound against the coefficient $a$ of an AR(1)
input, relative to the LMS bound at the same $a$, for $N=32$, $D=16$ and
$\De=1$; $a=0$ is white input. For $a>0.7$, rare bursting runs make the
simulated bound unrepeatable.}
\label{fig:col}
\end{figure}

\section{Results and Discussion}\label{sec:res}
Unless stated, the input is white Gaussian with $\sigma^2=1$, the plant
has $N=32$ unit-norm Gaussian coefficients, $\mathbf w_0=\mathbf 0$, $D=16$,
and theory uses $\E[(w^o_i)^2]=1/N$. Simulations average 200 runs (500 for
learning curves) with the same input, plant and noise for all algorithms.

As shown in Fig.~\ref{fig:bound}, the exact bound rises from $0.0337$ for
DLMS by 7\%, 17\% and 32\% for $\Ne=8$, 16 and 24 with $\De=1$, and at
$\Ne=16$ by 14\% and 9\% for $\De=4$ and 8. The first-order bound (\ref{eq:fo}) follows the same trend
about 10\% below the exact bound up to $\Ne=24$. The simulated bound, the
step size at which the noise-free ensemble MSE switches from decaying to
growing, rises with $\Ne$ as predicted and lies 6--11\% above the exact bound
up to $\Ne=24$, as a finite ensemble underrepresents rare large runs near
the boundary and the tapped delay line departs from the independence
assumption. This margin is largest for DLMS, so the simulated gain over DLMS
is smaller, 10--16\% and 19--27\% for $\Ne=16$ and 24.

For $\xi_{\min}=0.01$, the exact steady state (\ref{eq:Fex}) follows the
simulated misadjustment in Fig.~\ref{fig:misadj} (top): at $u=0.02$ it gives $0.832$ for DLMS and $0.649$ for $\Ne=16$,
against $0.848$ and $0.656$. At $u=0.025$ the exact values are $1.66$ and
$1.09$, against $1.77$ and $1.12$, whereas the first-order expression
(\ref{eq:F}) gives $2.29$ for DLMS.

Fig.~\ref{fig:misadj} (bottom) tests (\ref{eq:Fmom}) on 54 delay
profiles: at $u=0.0025$, $2(\Fex-F_{\mathrm{LMS}})/u^2$ equals
$\sum_i\delta_i$ within 2.4\%; at $u=0.01$ and $0.02$ it exceeds it by up to
11\% and 25\%, the more uniform of two profiles with equal sum lying lower, as
the third-order term predicts. At practical step sizes, the full expression
(\ref{eq:Fex}) is therefore needed.

Since DELTA lowers the misadjustment at a given $u$, each algorithm uses
the $u$ that gives the same misadjustment, $\Fex(u)=\mathcal M/(1+\mathcal M)$. Fig.~\ref{fig:conv}(a) shows the curves, with theory from
(\ref{eq:mse}), for $\mathcal M=1$. DLMS
then uses $u=0.0214$ and needs 399 samples to reach $-30$~dB in simulation
(404 predicted), whereas DELTA with $\Ne=16$ and 24 uses $u=0.0242$ and
$0.0263$ and needs 336 and 298 samples (341 and 299 predicted). The recursion
predicts the convergence time of all five algorithms within 5\%; the
deviations come from the independence assumption, which a tapped delay line
does not satisfy. When the simulation instead draws an independent
regressor vector at every sample, which satisfies the assumption, the
recursion and the simulation agree within 0.5\%, so the remaining deviation
is due to the assumption and not to the recursion.

Fig.~\ref{fig:conv}(b) shows the speed-up over DLMS against the
misadjustment. By (\ref{eq:Fmom}), the delays affect the misadjustment
only at second order in $u$, so at small $\mathcal M$ all algorithms use
nearly the same step size and converge equally fast; at $\mathcal M=0.1$ the
speed-up is at most 3\%. It grows with $\mathcal M$, reaching 1.18 and 1.35
for $\Ne=16$ and 24 at $\mathcal M=1$ in theory and 1.19 and 1.34 in
simulation. At $\mathcal M=2$ the simulated speed-up falls below the
prediction (1.06 against 1.23 for $\Ne=16$), because DLMS then operates near
its bound, where the simulation is more stable than predicted
(Fig.~\ref{fig:bound}).

Fig.~\ref{fig:conv}(c) gives the trade-off in $\Ne$ and $\De$ at
$\mathcal M=1$. The speed-up grows faster than linearly in $\Ne$, from 1.08
at $\Ne=8$ to 1.67 when all taps use $\De=1$. Increasing $\De$ from 1 to 2
costs little, and the gain at $\Ne=24$ falls from 1.35 for $\De=1$ to 1.29 for
$\De=4$ and 1.20 for $\De=8$. The early delay must therefore remain well below
$D$.

The analysis assumes white input; correlation is examined by simulation with
a unit-power AR(1) input. Since all bounds, that of LMS included, decrease as
$a$ grows, Fig.~\ref{fig:col} shows each relative to the LMS bound at the
same $a$, which isolates the penalty of the delay. For DLMS, this penalty grows with the correlation:
DLMS retains 64\% of the LMS bound for white input but only 37\% at $a=0.7$.
DELTA stays above DLMS at every $a$ and retains 69\%, 72\% and 80\% for
white input and 46\%, 57\% and 78\% at $a=0.7$ for $\Ne=8$, 16 and 24.
With $\Ne=24$, the relative bound is thus almost unaffected by the
correlation, and the gain over DLMS rises from 1.25 for white input to 2.1 at
$a=0.7$. The more correlated the input, the more is gained by shortening the
loop of the newest taps.

\section{Conclusion}\label{sec:conc}
This letter showed that the adaptation delay of a pipelined LMS filter need
not be uniform: with the late-tap output formed outside the loop, only the
newest taps close a short one. The exact analysis of DELTA for any
tap-dependent delay profile makes the number of short-loop taps a design
parameter beside the pipeline depth. With one extra multiplication, 24 of 32
short-loop taps raised the bound of DLMS by 32\% (19--27\% in simulation)
and sped up convergence 1.35 times at a misadjustment of one, with a larger
gain for correlated input.

\bibliographystyle{IEEEtran}
\bibliography{ref}
\end{document}